\documentclass[12pt,a4paper]{article}
\usepackage[english]{babel}
\usepackage{newlfont}
\usepackage{color}
\usepackage{graphicx} 
\usepackage{subcaption}
\usepackage{siunitx}
\usepackage{commath}
\usepackage{hyperref}
\usepackage{tikz-feynman}
\usepackage{amsfonts}
\usepackage{amsmath}
\usepackage{amssymb}
\usepackage{physics}
\usepackage{float}
\usepackage{comment}
\usepackage{multicol}
\usepackage[b]{esvect} 
\usepackage{subcaption}
\usepackage[toc,page]{appendix}
\usepackage[backend=biber, style=phys, biblabel=brackets, eprint=true]{biblatex}
\usepackage{authblk}
\title{Statistical characterization of high-harmonic generation using  bright squeezed vacuum}
\author[1,2]{Giovanni Zotti}
\author[1,2]{Andrei Rasputnyi}
\author[3]{Sili Yi}
\author[3]{M. Suman}
\author[1,4]{Francesco Tani}
\author[3,5]{Misha Ivanov}
\author[1,2,6]{Maria Chekhova}

\affil[1]{Max Planck Institute for the Science of Light, Erlangen, Germany}
\affil[2]{Department of Physics, Friedrich--Alexander-Universit\"at Erlangen--N\"urnberg, Erlangen, Germany}
\affil[3]{Max Born Institute, Berlin, Germany}
\affil[4]{UMR 8523---PhLAM---Physique des Lasers Atomes et Mol\'ecules, Universit\'e de Lille, CNRS, Lille, France}
\affil[5]{Department of Physics, Humboldt University, Berlin, Germany}
\affil[6]{Faculty of Electrical and Computer Engineering, Technion---Israel Institute of Technology, Haifa, Israel}
\date{}

\begin{document}

\maketitle
\begin{abstract}
Recent experimental and theoretical findings suggest that the photon statistics of high harmonics carry information that yields and spectra cannot access about the strong-field response of matter. However, existing measurements track the harmonic statistics while physically scanning the driving intensity, which makes them prone to slow drifts and mixes genuine emission properties with driver fluctuations amplified by the nonlinear interaction. Here we introduce a statistical sampling approach in which high-harmonic generation in solids is driven by bright squeezed vacuum, whose broad photon-number distribution covers a wide intensity range from shot to shot. Postselecting narrow intensity bins that act as pseudo-coherent drivers, we reconstruct the power scalings and second-order correlation functions of harmonics from subwavelength lithium niobate and gallium phosphide films in a single acquisition, as well as separating the contribution of the driver fluctuations from that of the emission. We find that the harmonics carry an excess variance, independent of the propagated driver fluctuations. Such excess variance decreases with intensity but, in the nonperturbative regime, shows bursts at specific intensities, simultaneously for all harmonic orders. Our approach establishes intensity-resolved photon statistics as a spectroscopic probe of strong-field dynamics that is not prone to slow drifts and readily applicable to more exotic materials and platforms.
\end{abstract}
\section{Main}
High-harmonic generation (HHG) is an extremely nonlinear process in which a strong light driver causes matter to emit a train of attosecond pulses, whose spectrum contains harmonics of the input carrier frequency \cite{GeneralReview}. The generated harmonics can span a wide spectral range, up to deep ultraviolet or X-ray, establishing HHG as a tabletop platform for generating coherent light at high photon energies~\cite{Xray1,Xray2,Xray3}. Additionally, the discovery of HHG has played a pivotal role in the birth of new research areas in ultrafast optics, in particular attosecond spectroscopy~\cite{atto1,atto2,ReviewHHGspectroscopy,Petahertzelectronics}.

Despite the plethora of established applications, a thorough explanation of HHG is still lacking, owing to the many degrees of freedom involved. This resulted in the development of approximate solutions, most famously the strong-field approximation (SFA)~\cite{SFApaper} in gases and single-active-electron approximation in solids~\cite{Vampa_theory,BookHHGsolids,quantuminatto}. New experimental and theoretical studies are needed to advance beyond this picture~\cite{quantuminatto}.

Recently, experimental findings showed that solid-state harmonics can feature nonclassical photon-number correlations~\cite{Theidel1,theidel2} and quadrature squeezing~\cite{ido}. 
Accordingly, theoretical works predict that multiphoton resonances in strongly-driven systems can lead to the generation of highly quantum-correlated harmonics~\cite{Sili_massive_entangled,suman2026quantumopticsharmonicgeneration}.
These theoretical advances lack comprehensive experimental validation, requiring new tools and protocols to probe the statistical properties of HHG efficiently.

In particular, data on the harmonic yields, spectra, and temporal profiles give information only on the first-order intensity moments, which is insufficient to reconstruct the state of the light. Moreover, these properties are inherently blurred by spatiotemporal averaging over the driving beam profile and pulse envelope, washing out subtle intensity-dependent features. According to quantum-optical spectroscopy~\cite{Kira2011}, higher-order statistical moments of the emitted light can reveal microscopic many-body dynamics, which are hidden in mean-value observables. The inclusion of second- and higher-order correlation functions~\cite{Theidel1,theidel2} indeed demonstrated photon bunching, increasing at low intensities, and  pairwise correlations between harmonics of different orders in semiconductors. Additionally, theoretical works suggest that higher-order correlation functions are less affected by focal averaging~\cite{delapena}, making them a powerful probe for photon-number fluctuations, and possibly sensitive to mechanisms such as channel closing in atomic gases~\cite{channelclosingATIPaulus,ChannelclosingBurgdofer1,ChannelclosingBurgdofer2}. 

Nonetheless, the limitations of the experimental implementations in Refs.~\cite{Theidel1,theidel2} hinder the effectiveness of the procedure. The need to scan the driving intensity over a broad range physically makes it technically demanding to measure
fine variations in the harmonic properties smoothly and continuously. The procedure is exposed to slow technical drifts (laser power, temperature etc.) between different intensity settings, which can be difficult to fully account for. In addition, a correct interpretation of these correlation measurements requires separating genuine properties of the emission from trivial contributions, in particular fluctuations in the laser power.

To overcome these limitations, we propose an experimental protocol based on shot-to-shot statistical sampling using bright squeezed vacuum (BSV), whose broad photon-number distribution spans a wide dynamic range of intensities without physical attenuation. BSV is a macroscopic nonclassical state of light, recently shown to reach intensities sufficient to drive HHG in solids, both when combined with a strong coherent field~\cite{Lemieux2025,DudovichBSVperturb} or as the sole driver~\cite{Rasputnyi2024,entangledphotonpairs}. Additionally, it was used as the driver of other strong-field effects, including electron emission from metal needle tips~\cite{Heimerl2024,Heimerl2025} and atomic ionization~\cite{Jiang2026,liu2026,singleshotbsv}. In particular, Refs~\cite{Rasputnyi2024,Heimerl2025,singleshotbsv} have shown that conditioning on a certain photon number in a BSV pulse, i.e. projecting the light state onto a pseudo-coherent state \cite{pseudocoh}, results in photoelectron energy spectra reproducing those generated by a coherent driver with the same average photon number. By recording the single-shot energy of a small tapped-off fraction of the BSV driver simultaneously with the generated harmonics, we postselect narrow energy bins to reconstruct the intensity-dependent harmonic response without scanning the driver pulse energy. Because the pulse energy fluctuates randomly from shot to shot, the entire intensity range is sampled orders of magnitude faster than the laser power and alignment drift. While one could attempt to emulate such fluctuations by actively modulating a coherent laser, by using transmissive or reflective modulators, our BSV source provides them intrinsically and with minimal complexity. It offers distortion-free intensity fluctuations, related to the exponentially decaying photon-number distribution: extreme-intensity events occur at a low effective repetition rate, suppressing cumulative sample damage (e.g., from un-recombined electron-hole plasma or thermal load), while frequent lower-energy shots continuously build statistics~\cite{Rasputnyi2024}.\par
Importantly, statistical sampling allows us not only to scan the driver pulse energy, but also to control its fluctuations and study its effect on the generated harmonics. Under an appropriate choice of the energy bins, the photon-number statistics of the driver are similar to those of a pseudo-coherent state, i.e. its second-order correlation function $g^{(2)}_{\omega}\approx 1+\frac{Var(I_{\omega})}{\langle I_{\omega}\rangle ^2}$, where $I_\omega$ is the intensity, is close to 1 and independent of the intensity. We then change the bins to target different values of $g^{(2)}_{\omega}$ and study how the driving field fluctuations affect those of the harmonics (see Methods for details).\par
\begin{figure}[h!]
\includegraphics[scale=0.5, trim={0.3cm 0cm 0cm 0cm},clip]{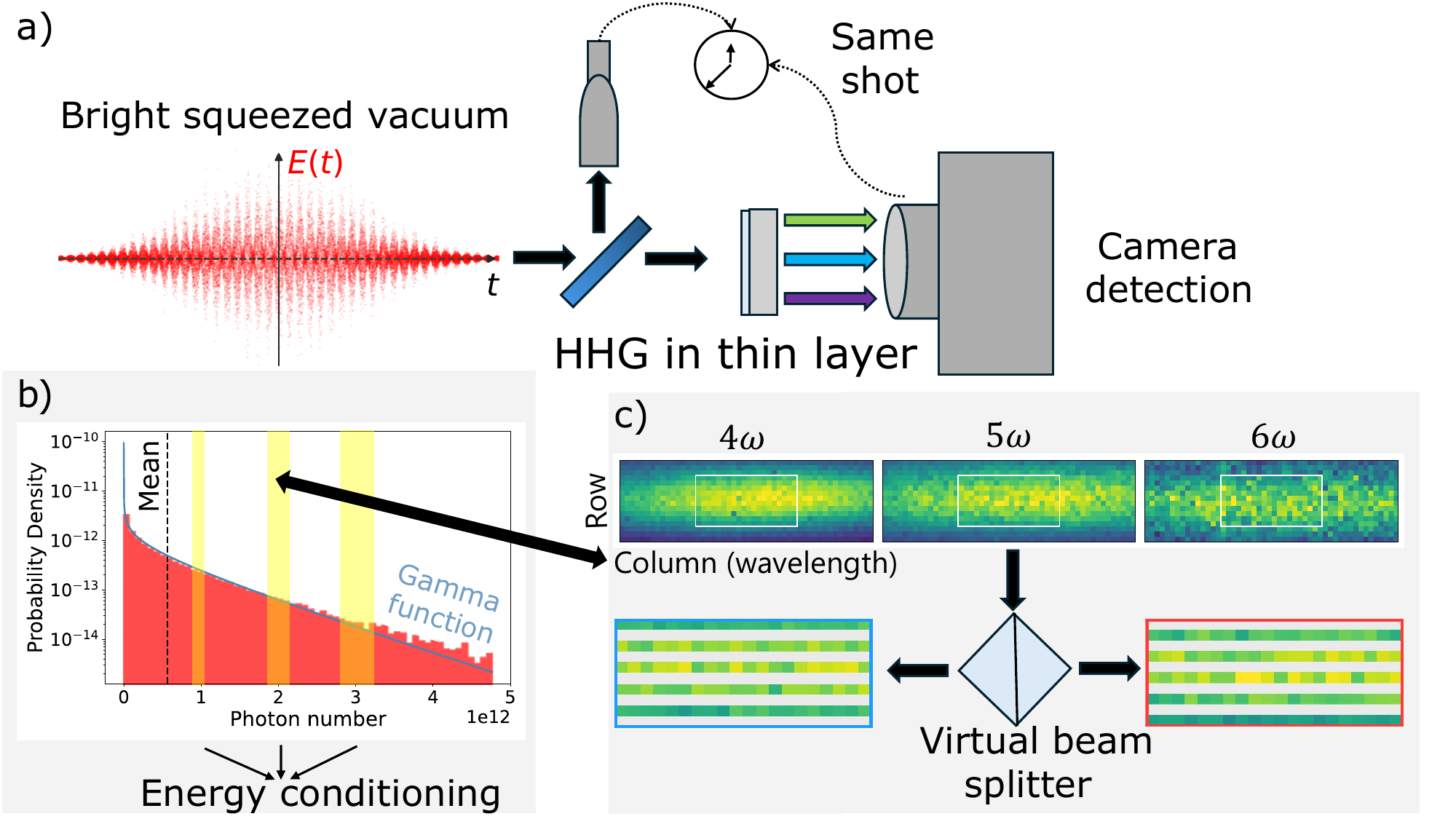}
\centering
\caption{\textit(a): Schematic illustration of the experimental setup. BSV drives HHG in sub-wavelength nonlinear films. Different harmonics are spatially separated and sent into a camera, while a small pick-up of BSV is sent into a photodetector, to enable single-shot energy-resolved detection of the emitted harmonics. (b): Photon-number distribution of BSV measured by the photodetector. Yellow areas indicate symbolically energy bins, used to project the initial state onto a pseudo-coherent state. Their size increases with intensity, to mimic a coherent driving field's statistics in each bin. (c): Average intensity distributions on the camera for harmonics IV, V, and VI generated from the LN layer at a conditioned driving intensity $I=2$ $\mathrm{TW/cm^2}$ (top). White frames show the regions selected to measure the yields and statistical properties of the harmonics. Second- and higher-order correlation functions are measured by selecting different pixel regions, effectively using the camera as a virtual beam splitter for a Hanbury Brown-Twiss-like setup.}
\label{fig:conceptual_scheme}
\end{figure}

We apply our statistical sampling strategy, schematically illustrated in Fig. \ref{fig:conceptual_scheme}, to study both the yields and statistical properties of harmonics IV-VII in subwavelength films of lithium niobate (LN) and gallium phosphide (GaP). 

In particular, our approach allows us to characterize variations of the local slope of harmonic yields finely and to measure the  dependence of the harmonics statistical properties on the intensity.
By resolving not only the yield but also the second-order correlation function of the harmonics, our approach establishes photon-number fluctuations as a powerful spectroscopic tool in extreme nonlinear optics. This statistical sampling unveils intensity-dependent dynamics of the strong-field response that remain inaccessible through conventional macroscopic observables.

\section{Power scalings of high harmonics}
We first apply our method to measure the power scalings of the harmonics generated from the LN and GaP samples by our BSV source. The polarization of the driver is set so as to maximize even-order harmonics (the results with the orthogonal polarization, minimizing even-order harmonics, are shown in Supplementary). The sample is oriented such that the BSV pulse reaches the nonlinear layer before the substrate, so that the propagation effects experienced by the driving field are minimized. In this configuration, it is possible to detect harmonics IV-VII from LN and IV, V from GaP. (The low-intensity threshold is dictated by the noise of the camera, the high-intensity threshold by the saturation of the camera for the strongest harmonic.) For each sample, 60000 pulses are acquired.
We convert the measured harmonic yields into photon numbers by accounting for the camera's conversion factor and quantum efficiency (see Supplementary). The resulting curves are shown in Fig. \ref{fig:scalings}.

\begin{figure}[!ht]
\includegraphics[scale=0.5,trim={0cm 2.5cm 0cm 2cm},clip]{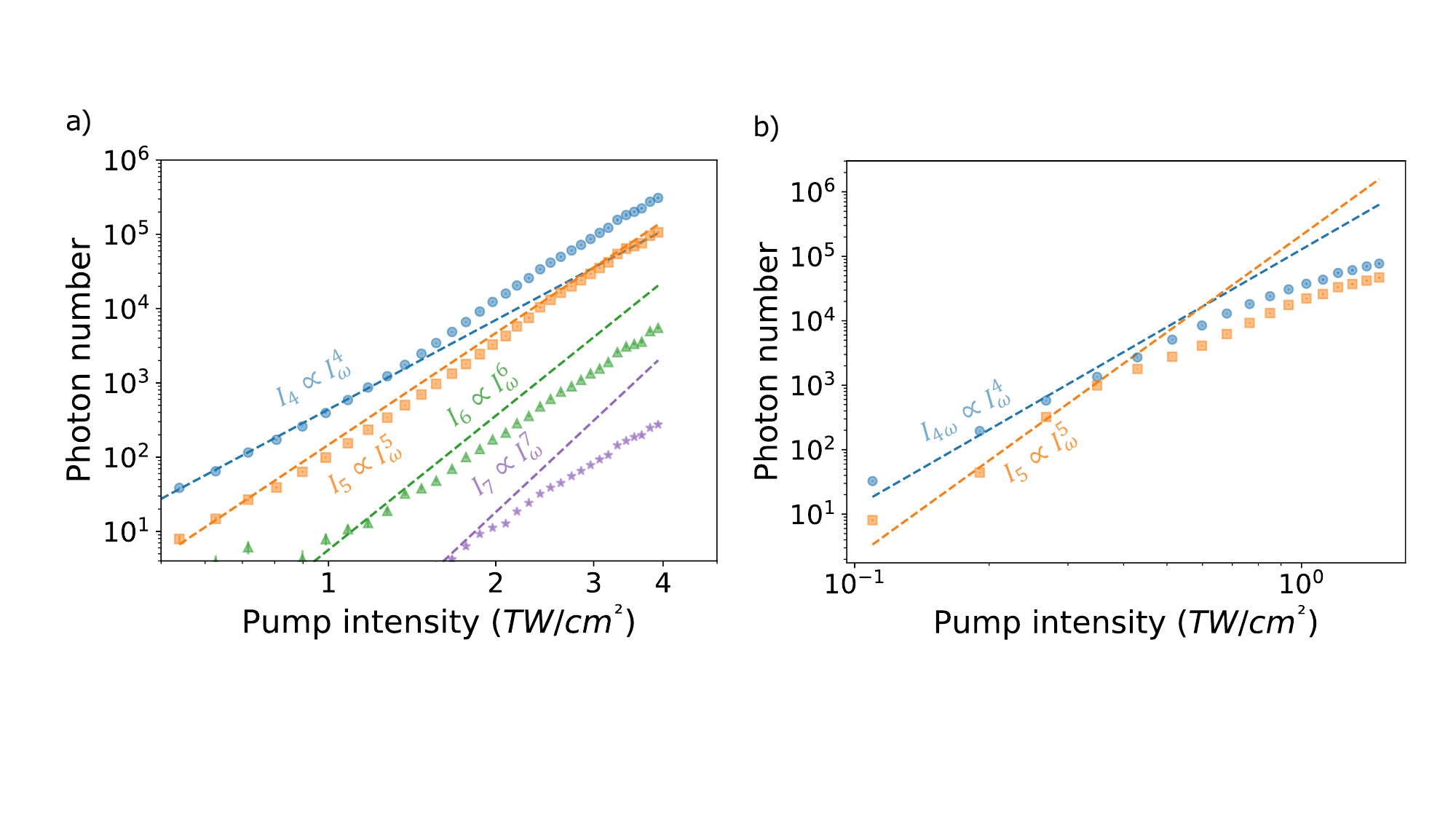}
\centering
\caption{Measured harmonic power scalings for LN (a) and GaP (b). The polarization of the driver is set to maximize the emission of even-order harmonics. The dashed lines indicate the fit with perturbative scalings at lower intensities.}
\label{fig:scalings}
\end{figure}
Fig. \ref{fig:scalings}(a) shows the scaling of harmonics from IV to VII from the LN sample. Harmonics VI and VII, both above the bandgap, show a clear deviation from the corresponding multiphoton scaling, with the slope decreasing at higher intensities. Harmonics IV and V, below the bandgap, exhibit some nontrivial slope variations, also indicating the onset of the nonperturbative regime~\cite{Vampa_strange_IV}.
Fig. \ref{fig:scalings}(b) shows the scaling of harmonics IV and V in GaP. Both harmonics are above the bandgap, and similarly to the LN case, at high driving intensities we observe a decrease in the slope. The high number of driver-intensity bins, enabled by the statistical sampling method we use, makes it possible to interpolate the experimental curves and estimate the local slope $k(I_\omega)=\frac{\mathrm{d}\log I_{n\omega}}{\mathrm{d}\log I_\omega}$ at each intensity (the measured values of $k(I_\omega)$ are shown in Supplementary).

\section{Effect of the driving field fluctuations}

Statistical sampling was already applied to the reconstruction of harmonic yields in Ref.~\cite{Rasputnyi2024}; however, a correct reconstruction of the harmonics' statistical properties requires an account for the fluctuations of the post-selected driving intensities. Classically, intensity fluctuations in the driver should lead to intensity fluctuations in the harmonics, enhanced through the nonlinear dependence~\cite{g2normalharmonics}. Since the intensity of the n-th harmonic scales as $I_{n\omega}\propto I_{\omega}^{k(I_{\omega})}$, with $k(I_\omega)$ defined above, we use standard error propagation to get the expression for its variance normalized to the square of the average intensity, $\mathcal{V}(I_{n\omega})\equiv\frac{Var(I_{n\omega})}{I_{n\omega}^2}$, which has the meaning of the squared relative  intensity fluctuations:
\begin{equation}
    \mathcal{V}(I_{n\omega})=\Big[ k(I_\omega) + I_\omega \frac{dk(I_\omega)}{dI_\omega} \ln I_\omega \Big]^2\mathcal{V}(I_{\omega}).
    \label{eq:total_propagation_norm_variance}
\end{equation}
For macroscopic photon number states, we can ignore the shot noise and use the approximation $g_{n\omega}^{(2)}(0)\approx1+\mathcal{V}(I_{n\omega})$. Then, Eq.~(\ref{eq:total_propagation_norm_variance}) becomes
\begin{equation}
    g^{(2)}_{n\omega}(0)-1\approx k^{2}(I_\omega)(g^{(2)}_{\omega}(0)-1),
    \label{eq:total_propagation_g2}
\end{equation}
where we ignored the derivative because the high harmonics power scalings are changing slowly with intensity. While $k(I_\omega)$ for each harmonic is fixed and can be found from its power scaling, the value of $g_{\omega}^{(2)}(0)$ can be modified by using BSV pulse energy bins of different sizes. Crucially, Eq.~(\ref{eq:total_propagation_g2}) shows that for each harmonic, $ g^{(2)}_{n\omega}(0)-1$ scales as $g^{(2)}_{\omega}(0)-1\equiv\mathcal{V}(I_\omega)$. For the generalization of this result to cross-correlation and higher-order correlation functions, see Supplementary.

We test this model in Fig. \ref{fig:g2_raw}, where the second-order-correlation function of harmonic V from the LN sample is considered.
\begin{figure}[!h]
\includegraphics[scale=0.7,trim={5cm 0cm 0cm 0cm},clip]{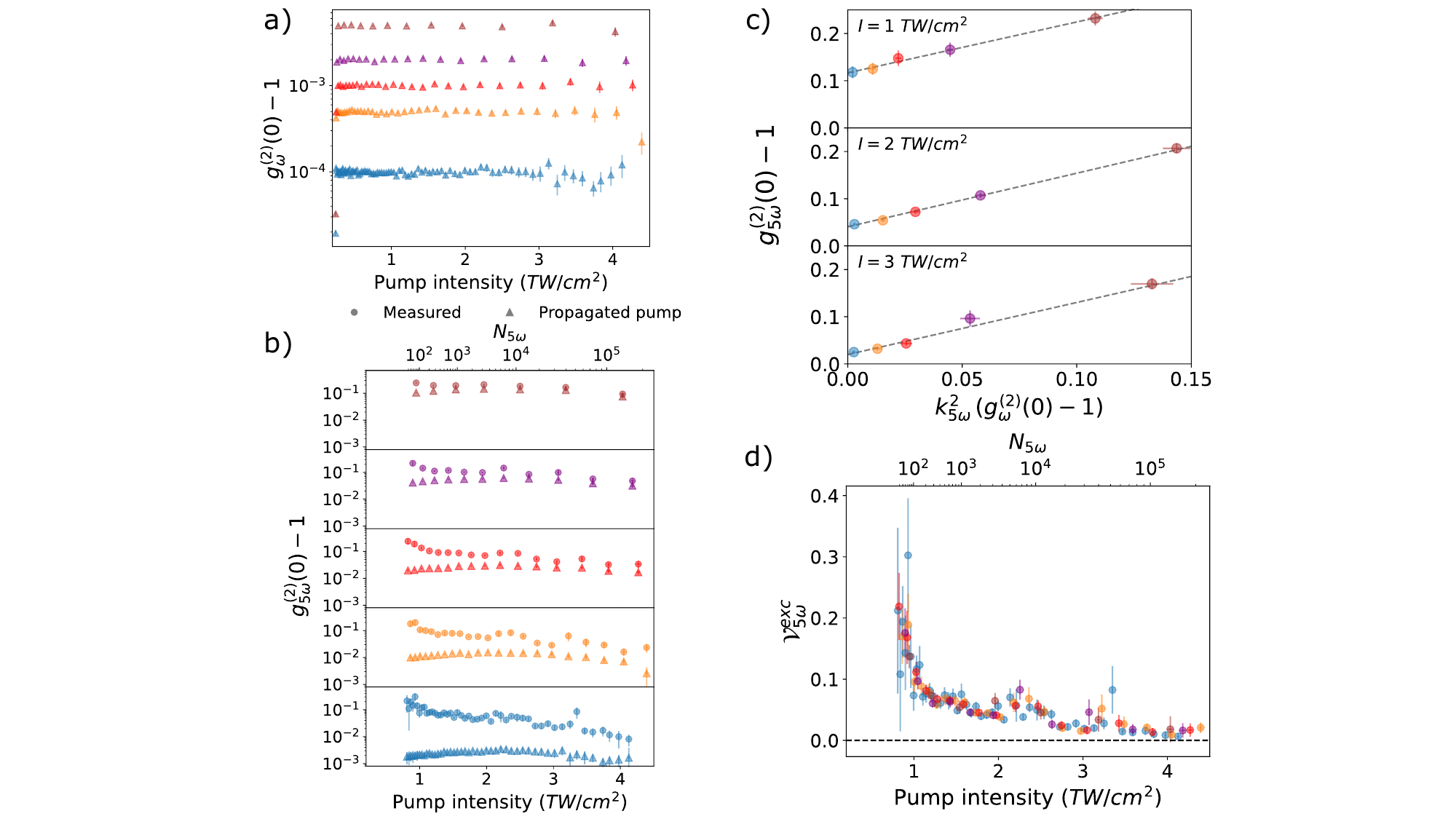}
\centering
\caption{(a): Values of $g^{(2)}_{\omega}(0)-1\equiv\mathcal{V}(I_\omega)$ for the driver obtained by using bins of different sizes. In all cases, $g^{(2)}_\omega$ is close to $1$ and  intensity-independent, well approximating a pseudo-coherent driver. (b): Comparison between the measured values of $g^{(2)}_{5\omega}(0)-1$ from LN (circles) and the propagated driving intensity fluctuations accounting for the V harmonic local scaling according to Eq.~(\ref{eq:total_propagation_g2}) (triangles), for different energy binning. 
(c) Measured values of $g^{(2)}_{5\omega}(0)-1$ plotted as a function of the propagated driving intensity fluctuations for three fixed intensities of the driver. The grey dashed lines are linear fits of the form $y=x+q$; (d) Measured excess values $ \mathcal{V}^{exc}_{n\omega}$ for different values of $\mathcal{V}(I_\omega)$, achieved by choosing different binning. In all panels, the same color is used for each value of $\mathcal{V}(I_\omega)$. The vertical error bars of $g^{(2)}_{\omega}(0)-1$ and $g^{(2)}_{5\omega}(0)-1$ values represent statistical uncertainties within each driving intensity bin, then propagated to the excess variance $ \mathcal{V}^{exc}_{5\omega}$ accounting  for the uncertainty of the slope $k(I_\omega)$ as well.}
\label{fig:g2_raw}
\end{figure}
Panel (a) shows the values of $g^{(2)}_{\omega}(0)-1\equiv\mathcal{V}(I_\omega)$ obtained by using driving intensity bins of different sizes, while panel (b) compares the expected classical effect of these fluctuations on $g^{(2)}_{5\omega}(0)-1$, calculated using Eq.~(\ref{eq:total_propagation_g2}) (triangles), and the corresponding values actually measured for harmonic V (circles). Interestingly, we observe that the measured fluctuations are systematically higher than the values expected from the propagated classical fluctuations of the driver. A simple model like the one in Eq.~(\ref{eq:total_propagation_g2}) can describe reasonably well the data only at significant driving intensity fluctuations $g^{(2)}_{\omega}(0)-1>0.005$, i.e. when the fluctuations in the driver dominate; for lower values, another contribution seems to be dictating the harmonics' statistics. To get a further demonstration, we fix three intensity values and plot the experimentally measured $g^{(2)}_{5\omega}(0)-1$ as a function of the estimated driving intensity fluctuations $k_{5\omega}^{2}(g^{(2)}_{\omega}(0)-1)$. For a fixed intensity, Eq.~(\ref{eq:total_propagation_g2}) predicts that this dependence is linear, with a slope approaching $1$ and without any offset. Fig. \ref{fig:g2_raw}c shows that a fit with a unity slope can indeed describe well the data, but only by introducing a non-zero offset. We can therefore conclude that a model describing the harmonic fluctuations solely by accounting for the propagation of the driver's fluctuations is insufficient to correctly describe the experimental data. To take this into account, we phenomenologically introduce an excess variance term $\mathcal{V}_{n\omega}^{exc}$ for the harmonics:
\begin{equation}
    \mathcal{V}^{exc}_{n\omega}= g^{(2)}_{n\omega}(0)-1-k^2(I_\omega)(g^{(2)}_{\omega}(0)-1).
    \label{eq:norm_var_fin}
\end{equation}
We find that the excess fluctuations described by Eq.~(\ref{eq:norm_var_fin}), classically unaccounted for, are independent of the driving intensity fluctuations: Fig. \ref{fig:g2_raw}(d) shows they are the same for all  different targeted values of $g^{(2)}_{\omega}(0)$. We use this normalized excess variance as our main parameter, measuring how it depends on the driving intensity in both LN and GaP samples.
Similarly, to characterize cross-correlations we introduce excess normalized covariance as
\begin{equation}
    \mathcal{C}^{exc}_{n\omega-m\omega}= g^{(2)}_{nm}(0)-1-k_n(I_\omega)k_m(I_\omega)(g^{(2)}_{\omega}(0)-1),
    \label{eq:norm_cov}
\end{equation}
where $g^{(2)}_{nm}(0)$ is the cross-correlation function between harmonics $n,m$ and $k_{n,m}(I_\omega)$ are their local slopes.

\section{Excess fluctuations of high harmonics}
\begin{figure}[!h]
\includegraphics[scale=0.5,trim={0cm 3.5cm 0cm 0cm},clip]{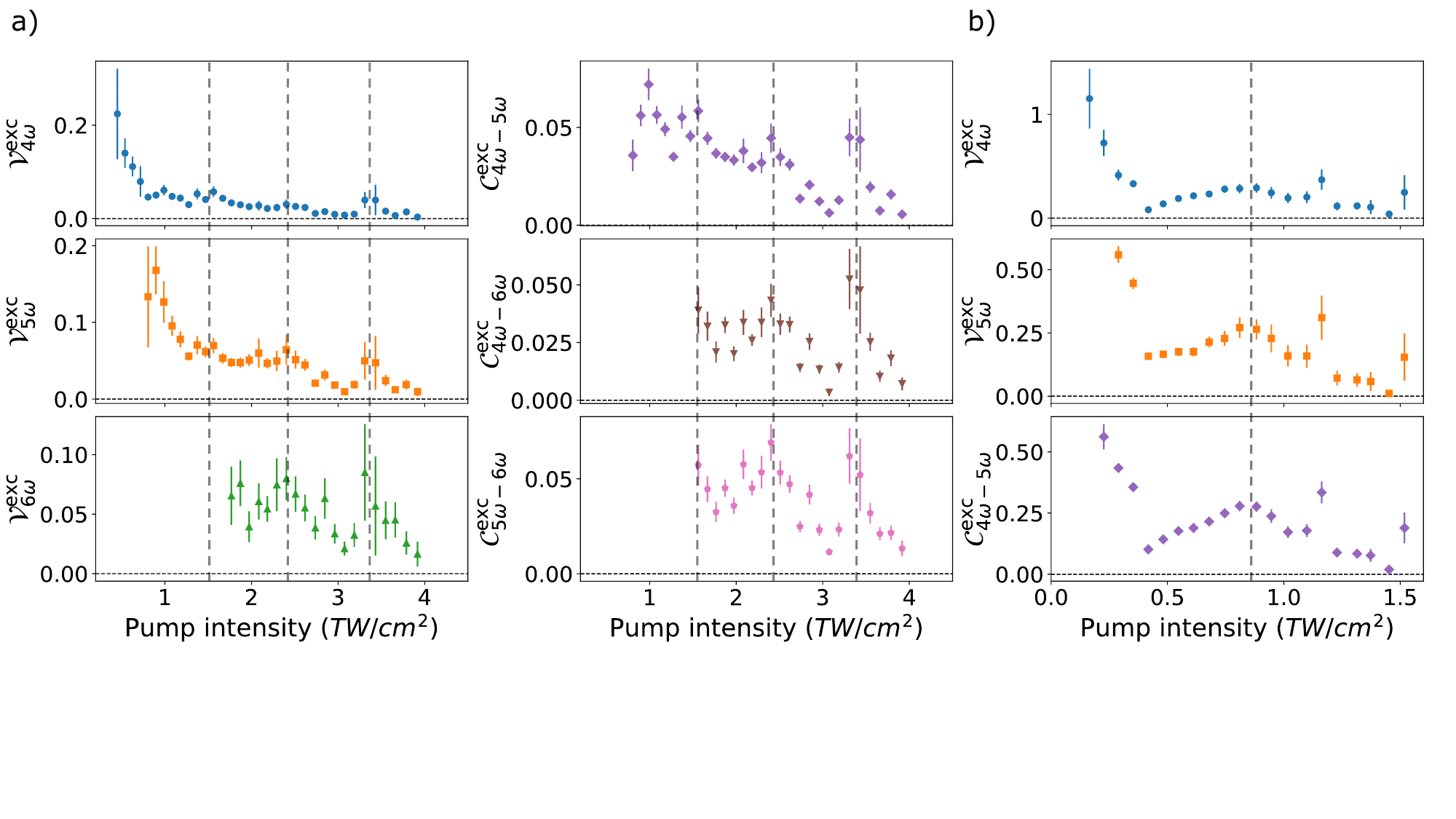}
\centering
\caption{(a): Measured normalized excess variances (left) and covariances (right) for harmonics IV--VI from LN. (b): Measured normalized excess variances for harmonics IV,V from GaP (top, middle) and their normalized excess covariance (bottom). In all plots, dotted black horizontal lines indicate the condition $ \mathcal{V}^{exc}_{n\omega}=0$ or $ \mathcal{C}^{exc}_{n\omega-m\omega}=0$, or the level of fluctuations  fully due to those of the driver. Dashed vertical lines indicate the position of the  bursts in the measured excess fluctuations, occurring at the same driving intensity for all harmonics. Vertical error bars represent statistical uncertainties, propagated to the excess variance and covariance.}
\label{fig:all_g2s_excess}
\end{figure}

We measure the excess  normalized variance and covariance  (\ref{eq:norm_var_fin},\ref{eq:norm_cov}) for harmonics IV, V, and VI  generated from the LN sample. Both variance and covariance are shown as functions of the driving intensity in Fig.~\ref{fig:all_g2s_excess}a. (The low signal-to-noise ratio for harmonic VII over the measured intensity range did not allow us to measure its statistical properties.) 

We observe that the excess bunching decreases with intensity for all harmonics, in agreement with the results of previous experiments~\cite{Theidel1, theidel2}. However, on top of this trend, we observe some burst-like structures appearing in all harmonics at the same intensities. These bursts are located within the nonperturbative regime, they are roughly equidistant in the driving intensity, and they are repeatable between different measurements or when selecting different subsets of the same measurement. We observe analogous features when measuring the third-order correlation functions (see Supplementary).  \par
We then consider the excess variance for IV and V harmonics emitted from the GaP sample (Fig.~\ref{fig:all_g2s_excess}b). We see features which confirm the previous picture: a main decreasing trend, on top of which a sudden enhancement appears when entering the nonperturbative regime. In this case, it is more difficult to assess whether we have one peak or rather two overlapping peaks.

We repeat these measurements after changing the polarization of BSV, so as to minimize the emission of even-order harmonics, and observe similar behavior for both samples (see the Supplementary for details). To assess the validity of our approach, we also adapt our BSV source to generate an alternative pseudo-coherent driver ($g^{(2)}_\omega(0)\approx 1.02$) at $2000$ nm, with spectral bandwidth similar to the one of our BSV (see Supplementary for details). With this driver for HHG in LN, we measure the excess normalized variance of harmonic VI as a function of the intensity, again observing some burst-like structures unrelated to the driver fluctuations (see Supplementary for details). 

\section{Effect of driver propagation through the substrate}
To further assess the correctness of our observations, we repeat the same procedure after flipping the sample, so that the BSV propagates through the substrate before reaching the LN film. Owing to the relatively large thickness of the substrate and the high peak intensity, we expect the driving field to experience some Kerr-induced nonlinear effects -- like self-focusing and self-phase-modulation -- while traveling through the substrate, possibly acquiring additional fluctuations before driving HHG. We indeed find that the BSV experiences such effects, as suggested from the transmitted BSV spectra (see Supplementary). However, if the burst-like structures are related to mechanisms happening inside the layer, they should be repeatable at similar driving intensities regardless of the driver's intensity fluctuations. 

After flipping the sample, we can immediately observe a novel feature in the harmonics, which is an intensity-dependent blue shift. The spectrum of harmonic IV as a function of the driving intensity is shown in the left panel of Fig. \ref{fig:orientations}a (see Supplementary for the calibration of the column index on the camera to wavelength). 

\begin{figure}[!ht]
\includegraphics[scale=0.5,trim={0cm 0cm 0cm 0cm},clip]{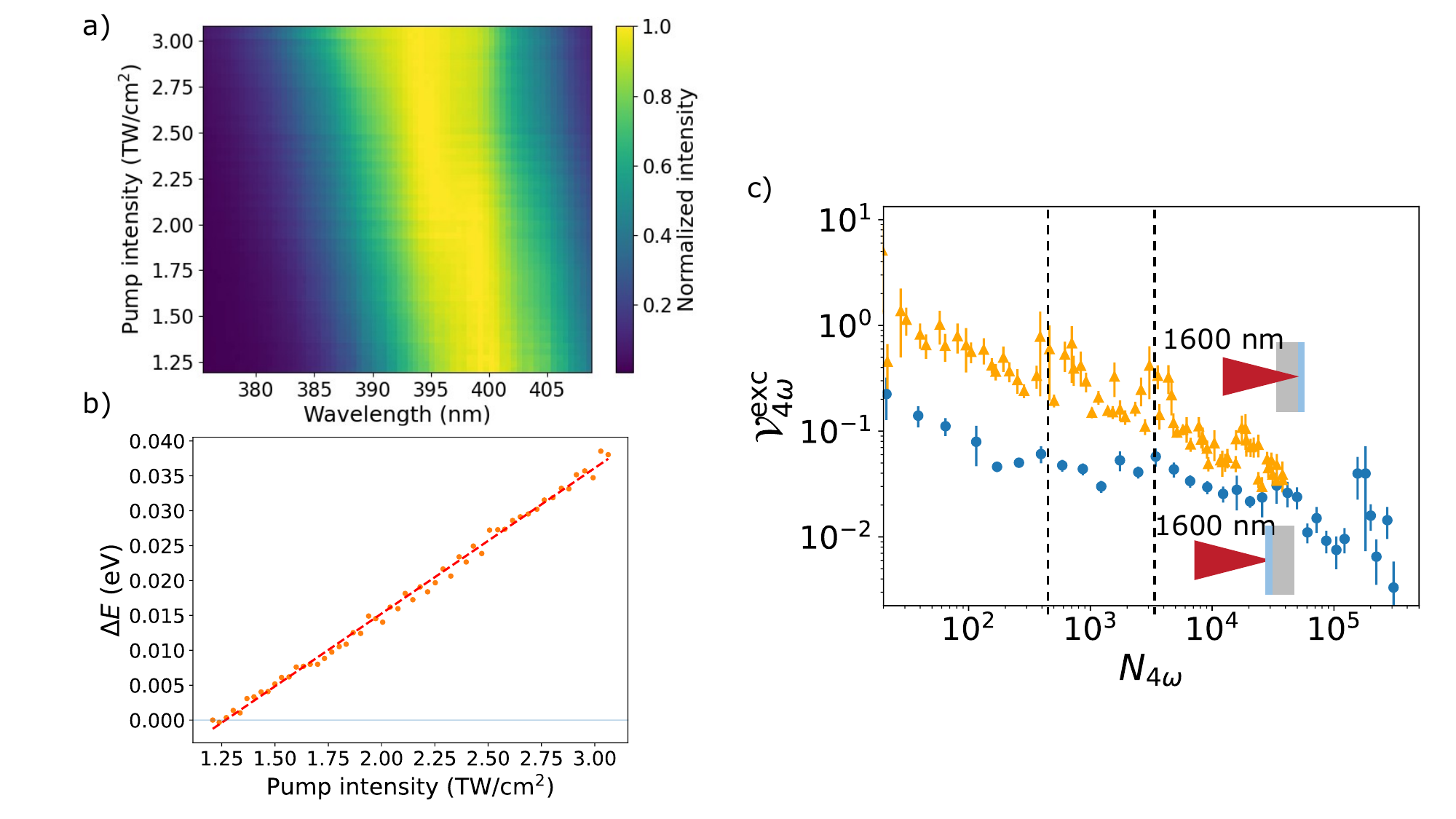}
\centering
\caption{(a) Spectrum of harmonic IV from LN measured as a function of the driving intensity. (b) Corresponding dependence of the energy shift on the driving intensity. The red dashed line is a linear fit. (c) Comparison between the normalized excess variance of harmonic IV from LN in the substrate-layer (orange points) and layer-substrate (blue points) configurations, as a function of the measured photon number in  harmonic IV. The dashed vertical lines indicate the position of the  bursts in the measured excess variance, occurring at the same driving intensity for all harmonic orders. Vertical error bars represent statistical uncertainties, propagated to the excess variance. 
}
\label{fig:orientations}
\end{figure}

In particular, the energy shift as a function of the driver intensity (Fig. \ref{fig:orientations}b) follows a linear dependence, which points at the Kerr nonlinearity being responsible for it. (Electron-hole carrier induced blue shift would scale as a power law, with the exponent given by the ratio between the LN direct bandgap and the driver energy~\cite{Blueshift}.) We relate the observed blue shift of the harmonics to the Kerr nonlinear phase acquired by the driver while propagating through the substrate. In particular, such nonlinear phase is expected to act as a positive intensity-dependent chirp when considering a local expansion around the peak of the driving pulse, and studies have shown that positively chirping the driving pulse will result in the blue shifting of the generated harmonics, in both gases~\cite{Petrakis2021} and solids~\cite{Zhao_2025}.\par
We finally consider the effect of this Kerr interaction, experienced by the driver during its propagation, on the fluctuations in the generated harmonics, by measuring again the excess variance $\mathcal{V}^{exc}_{n\omega}$. Figure~ \ref{fig:orientations}c compares the results obtained for the substrate-layer configuration with the ones for the previous (layer-substrate) case. Since in the substrate-layer configuration, propagation effects make it difficult to estimate the effective driving intensity, we compare the two curves as a function of the harmonic photon number.\par

In the substrate-layer configuration, we see fluctuations systematically exceeding the ones observed for the other configuration over the entire intensity range. However, this does not appear to change the overall trend, with the excess variance decreasing with intensity but showing some burst-like structures, appearing at certain intensities. This indicates that the propagation effects mainly change the overall level of the fluctuations, while the positions of the burst-like structures are largely preserved, pointing to an origin inside the layer. Importantly, the photon numbers at which the bursts occur are very similar, especially at low photon numbers. The difference in the positions of the bursts at higher photon numbers might come from the analysis procedure not compensating for the blue shift. We keep the analysis region fixed for all intensities; at high intensities the blue-shifted harmonic walks from it, leading to an underestimated photon number.

\section{Discussion}
Driving HHG with BSV and using statistical sampling, we measure smoothly the intensity dependences of both the yields and photon-number fluctuations of high harmonics, with significant technical advantages over the standard way of scanning the intensity of a coherent driver. The advantages include the removal of slow drifts and reduced sample damage. 

Using this method, we are able to measure finely the power scalings, accurately probing local changes of slopes after transitioning to the nonperturbative regime. Further, we measure the behavior of the second-order correlation functions for different harmonics versus the driving intensity. We observe  excess fluctuations  at low photon numbers, in agreement with the trend observed in previous experiments~\cite{Theidel1}.   It is important to stress that, in contrast to Ref.~\cite{Theidel1,theidel2},  we observe no violation of the Cauchy–Schwarz inequality. This is expected in our experiment: nonclassical contributions to normalized correlation functions scale as $1/\langle N \rangle$ and are negligible at the photon numbers probed in this work ($10–10^5$ photons per pulse), well above those in \cite{Theidel1,theidel2}.

Meanwhile, our experiment provides access to classical excess fluctuations that significantly enrich the picture: we observe that the  decrease of the photon-number fluctuations is not smooth, but contains bursts after transitioning to the nonperturbative regime, meaning that the harmonics have higher bunching at specific intensities. Burst-like structures are also observed when scanning the intensity with a quasi-coherent driver. 

Similar oscillations of the correlation functions have been  predicted by fully quantum simulations of HHG in atomic gases~\cite{delapena} and attributed to channel-closing mechanisms. In solids, this picture should still hold, despite an inevitably higher degree of complexity induced by the contribution of collective degrees of freedom and processes like dynamic Stark shift or exciton formation. The approximately constant spacing between different bursts with the driver intensity suggests that the leading mechanism might indeed be related to the ponderomotive energy. However, the large uncertainty and the weakness of the bursts makes it difficult to confirm this without theoretical investigation. Nonetheless, we can reasonably assume that the observed effects are caused by mechanisms intrinsic to HHG, since our configuration minimizes both propagation effects, thanks to the sub-wavelength thickness of the layer, and thermal effects, thanks to the low repetition rate of the laser.\par
Finally, we use our procedure to study in detail how Kerr-induced nonlinearities experienced by the driver while propagating through the substrate affect HHG. We observe intensity-dependent blue shift of the harmonics, scaling linearly with the driving intensity, and enhanced fluctuations across the entire range of intensities.

\section{Conclusion}
We have introduced a novel experimental protocol for characterizing the properties of HHG in solids as a function of the driving intensity, relying on the usage of a driving field inherently characterized by broad photon-number distribution -- BSV. By means of simultaneous, single-shot detection of the BSV pulse energy and the corresponding  harmonics, we condition on the driving intensity to measure the yield and fluctuations of the harmonics at a range of  driving intensities covering $0.5 - 4 \mathrm{TW}/\mathrm{cm}^2$.

The technical advantages of this method allow us to reconstruct the full dependence of the harmonic yields on the driving intensity, with an access to the local changes of slope in the nonperturbative regime.

Most importantly, we characterize fluctuations of the high harmonics as functions of the driving intensity. We demonstrate that the observed fluctuations are significantly higher than those caused by the fluctuations of the driver; rather, an additional variance term independent of the driving field fluctuations should be introduced. 

We investigate how this excess variance depends on the driving intensity, in sub-wavelength thick layers of LN and GaP. In both cases, we find that the excess fluctuations generally decrease with the photon number, meaning that the propagated driver fluctuations fully explain their behavior only at higher intensities. We therefore confirm the picture previously reported in several experiments. However, our technique unveils that this decrease is non-monotonic; rather, we observe  enhanced fluctuations  at specific driving intensities, simultaneously for all harmonic orders. This effect  indicates the presence of underlying strong-field driven mechanisms affecting the statistical properties of HHG.

Finally, we investigate how the propagation of the driving field through the substrate affects the generated harmonics. We observe a blue shift scaling linearly with the intensity, compatible with Kerr-nonlinearity driven mechanisms, and an enhancement in the generated harmonic fluctuations.

These results establish intensity-resolved photon statistics as a spectroscopic probe of solid-state HHG: features that are washed out in the harmonic yields become visible in their fluctuations. Combined with the theoretical description of the excess noise, this approach can identify the strong-field mechanisms that shape the statistical properties of the emitted light, a prerequisite for controlling them in semiconductors and more exotic platforms like 2D-materials.
\section{Experimental methods}
\subsection{Experimental setup}
\begin{figure}[!ht]
\includegraphics[scale=0.5, angle=270,trim={2cm 5cm 0cm 0cm},clip]{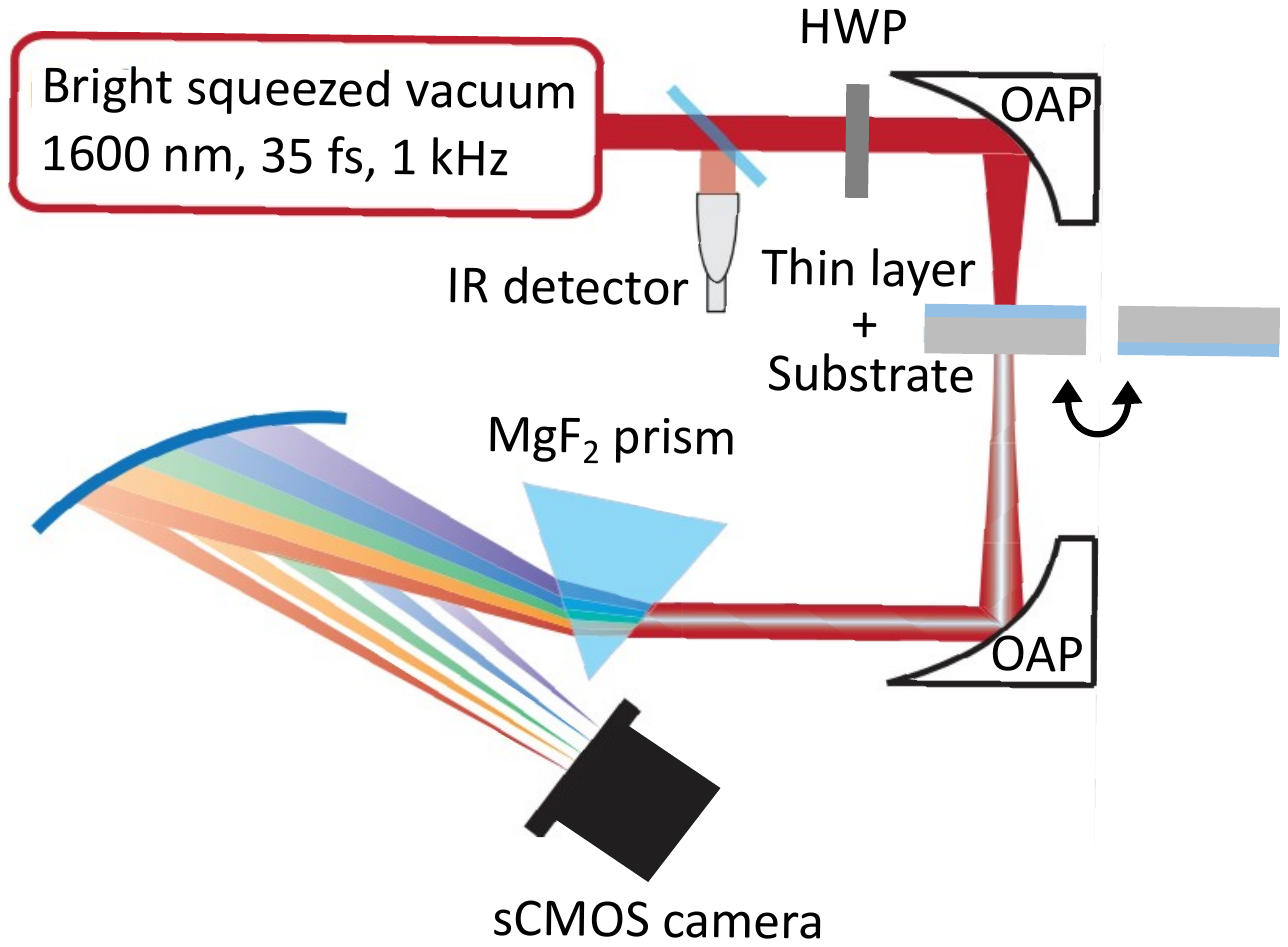}
\centering
\caption{\textit{Schematic of the experimental setup. IR: infrared; HWP: half-wave plate to control the polarization of the driver; OAP: off-axis parabolic mirror}}
\label{fig:experimental_setup}
\end{figure}

Figure~\ref{fig:experimental_setup} shows the schematic of our experimental setup.
Our BSV source (see Ref. \cite{Rasputnyi2024} for details) provides both spatially and spectrally single-mode BSV, centered at 1600 nm. The pulses are 35-fs long, with an average energy up to 100 nJ and a repetition rate up to 1kHz. A small part ($\approx 1$ $\%$) of the BSV is tapped off  and sent into a Ge-based photodetector (Thorlabs PDA50B2), allowing us to detect the driver energy pulse by pulse. The value of $g^{(2)}(0)$ for the full BSV distribution, calculated over 60000 pulses, is found to be $2.94\pm0.03$, certifying its single-modeness.

The BSV is polarization controlled by an achromatic half-wave plate (HWP, Thorlabs AHWP10M-1600) and sent into the HHG setup, consisting of a silver off-axis parabolic mirror (Edmund Optics, focal length $f=25.4$ mm, focusing it into a waist of  $w_0\approx 5$ $\mathrm{\mu m}$, and a UV-enhanced aluminium off-axis parabolic mirror collimating the output harmonics (Thorlabs MPD119-F01, $f=25.4$ mm). The harmonic radiation is then sent into a refractive $\mathrm{MgF_2}$ prism, and after this into a UV-enhanced aluminium spherical mirror (Thorlabs CM254-100-F01), which focuses different harmonics at different positions. We detect several harmonics simultaneously on the matrix of an sCMOS camera (Andor Marana-4BV6U). Since harmonics are focused onto the camera, we can select just a few rows on the matrix as the region of interest, achieving a frame rate up to 1 kHz for shot-by-shot detection. The capturing of single-shot spectra with a camera allows us not only to access different harmonics simultaneously, but also measure the second- and higher-order correlation functions without any physical beam splitter (see Supplementary materials for details).
Synchronous single-shot measurement of BSV photon number and the harmonics spectrum allows us to study the yield and fluctuations of the harmonics as functions of the postselected driving intensity.

We use two different samples. The first one is a 300-nm thick x-cut lithium niobate (MgO-doped LN, direct bandgap $\approx 4.2$ eV \cite{Rasputnyi2024}) film on a 500-$\mathrm{\mu m}$ thick fused silica substrate; the second one is a 400 nm thick GaP (direct bandgap $\approx$ $2.8$ eV \cite{GaPbandgap}) film on 4-$\mathrm{\mu m}$ thick $\mathrm{SiO_2}$ coated on a 150-$\mathrm{\mu m}$ thick sapphire substrate. We  set the BSV mean pulse energy approximately 70 nJ for LN and 30 nJ for GaP. The sub-wavelength thickness reduces the effects of the harmonics and the propagation of the driver through the sample. Additionally, we isolate the contribution of the driver propagation effects on the harmonic emission by comparing two configurations:  when BSV is directly focused into the layer and when it first propagates through the  substrate (Fig.~\ref{fig:experimental_setup}). The mean pulse energy of the BSV is measured by using a power meter (Thorlabs: S401C). This measurement also allows us to estimate the energy pulse by pulse, by knowing the ratio between the mean pulse energy retrieved from the power meter and the mean electrical signal on the photodetector.

\subsection{Conditioning on the driving intensity}
We condition on the BSV intensity to replicate a pseudo-coherent driver across the entire range of intensities of our BSV source, in order to study harmonic yields and statistical properties as a function of the driver intensity. This step requires particular care, since the used conditioning strategy will determine the driver fluctuations in each energy bin, which we expect to be propagated to the harmonics according to Eq. \ref{eq:total_propagation_g2}. A quasi-coherent driver is characterized not only by its mean value, but also by its higher-order correlation functions. In particular, a coherent driver should have the temporal second-order correlation function $g^{(2)}(\tau)=g^{(2)}(0)=1$, although all realistic laser sources have $g^{(2)}(0)$ slightly exceeding unity. Since the tapped-off portion of BSV we use for energy-conditioning contains much more than one photon per mode, we can use the macroscopic approximation $g^{(2)}_\omega (0)\approx1+ \frac{Var(I_\omega)}{\langle I_\omega \rangle ^2}$, where the second term has the meaning of squared relative intensity fluctuations, $(\sigma_{I_\omega}/I_\omega)^2$. We should therefore choose our driving intensity bins in such a way that this second term is the same for each bin and takes a certain targeted value, according to the fluctuations of a source we need to simulate.

For this purpose, we use two approximations. The first one is that the size of each bin is much larger than the limiting noise (ideally given by shot noise, in our case by detector noise). The second one is that the BSV intensity distribution is smooth, and therefore the distribution of intensities within each bin can be considered uniform.
If these assumptions are valid, we can achieve $g^{(2)}_\omega$ values independent of intensity and close to unity by grouping together pulses with similar energies to form bins of equal width $s$ in $\ln I_\omega$, i.e. of constant relative width $\frac{\Delta I_\omega}{I_\omega} = s$. For a uniform distribution of intensities within the bin, this corresponds to a relative intensity noise $\frac{\sigma_{I_\omega}}{\langle I_\omega\rangle} = \frac{s}{2\sqrt{3}}$, and therefore $g^{(2)}_\omega(0) = 1 + s^2/12$. Fig. \ref{fig:g2_raw} shows that the chosen energy conditioning strategy works very well in approximating an ideal coherent driver, resulting in values of $g_{\omega}^{(2)}(0)$ independent of the intensity and very close to 1 provided the bin sizes are small.

\subsection{sCMOS camera for measuring  correlation functions}
We exploit our camera-based detection to perform a Hanbury Brown-Twiss-like measurement without the need for any physical beam splitter. The idea relies on splitting, for each frame, the image of each harmonic in two regions, which correspond to the two output ports of our virtual beam splitter. By measuring the integrated intensities of harmonic $n$ $I^{reg1,2}_{n\omega}$ in these regions, we retrieve the value of $g^{(2)}_{n\omega}(0)$ as
\begin{equation}
g^{(2)}_{n\omega}(0)=\frac{\langle I^{reg1}_{n\omega }I^{reg2}_{n\omega}\rangle }{\langle I^{reg1}_{n\omega}\rangle\langle I^{reg2}_{n\omega}\rangle},
\end{equation}
where the averaging is over many frames. The uncertainty associated to the measured $g^{(2)}_{n\omega}(0)$ values is obtained by using standard error propagation of the uncertainties of the covariance $\langle I^{reg1}_{n\omega }I^{reg2}_{n\omega}\rangle$, calculated via bootstrap resampling of the pulses within each driving intensity bin, and the means $\langle I^{reg1}_{n\omega}\rangle$ and $\langle I^{reg2}_{n\omega}\rangle$, calculated as the standard deviation of the mean. This method can be easily generalized to cross-correlations and higher-order correlation functions.\par
The uncertainty of the driving $g^{(2)}_{\omega}(0)$ is calculated in the same way, by bootstrap resampling of the pulses within each driving intensity bin. The uncertainties of the excess variance and covariance are then estimated by using standard error propagation of $g^{(2)}_{n\omega}(0)$, $g^{(2)}_{\omega}(0)$, and $k(I_\omega)$ (see Supplementary for details) through Eqs. \ref{eq:norm_var_fin}-\ref{eq:norm_cov}.\par
Fig. \ref{fig:conceptual_scheme}c shows in more detail how both the harmonics and the two pixel regions are selected. For each harmonic, we first select the central part, so that the electronic noise associated with the number of pixels is reduced as much as possible. We verify that changing the selected region size does not change significantly the retrieved values of $g^{(2)}_{n\omega}(0)$, meaning we are properly selecting the entire modal content of the harmonic emission. We later apply to the selected central parts two (or three for third-order correlation functions measurement) pixel masks, consisting of alternated rows on the camera matrix (e.g. even and odd rows for the measurement of the second-order correlation function). This strategy is found to be highly resistant to beam point instability and cross-talks, as discussed in detail in the Supplementary Materials. Electronic noise is carefully evaluated and accounted for (see Supplementary for the detailed discussion).

\printbibliography

@ARTICLE{Vampa_strange_IV,
  author={Vampa, Giulio and McDonald, Chris and Fraser, Alec and Brabec, Thomas},
  journal={IEEE Journal of Selected Topics in Quantum Electronics}, 
  title={High-Harmonic Generation in Solids: Bridging the Gap Between Attosecond Science and Condensed Matter Physics}, 
  year={2015},
  volume={21},
  number={5},
  pages={1-10},
  doi={10.1109/JSTQE.2015.2402636}}

@article{Petrakis2021,
  author  = {Petrakis, S. and Bakarezos, M. and Tatarakis, M. and Benis, E. P. and Papadogiannis, N. A.},
  title   = {Electron quantum path control in high harmonic generation via chirp variation of strong laser pulses},
  journal = {Scientific Reports},
  year    = {2021},
  volume  = {11},
  number  = {1},
  pages   = {23882},
  issn    = {2045-2322},
  doi     = {10.1038/s41598-021-03424-3},
  url     = {https://doi.org/10.1038/s41598-021-03424-3}
}

@article{Zhao_2025,
doi = {10.1088/1674-1056/ada9dc},
url = {https://doi.org/10.1088/1674-1056/ada9dc},
year = {2025},
month = {mar},
publisher = {Chinese Physical Society and IOP Publishing Ltd},
volume = {34},
number = {3},
pages = {033201},
author = {Zhao, Yu and Liu, Xiao-Jin and Wang, Shuang and Huo, Xiao-Xin and Xing, Yun-He and Zhang, Jun},
title = {Frequency shifts of high-order harmonics from ZnO crystals by chirped laser pulses},
journal = {Chinese Physics B}
}

@article{
Xray1,
author = {Tenio Popmintchev  and Ming-Chang Chen  and Dimitar Popmintchev  and Paul Arpin  and Susannah Brown  and Skirmantas Ališauskas  and Giedrius Andriukaitis  and Tadas Balčiunas  and Oliver D. Mücke  and Audrius Pugzlys  and Andrius Baltuška  and Bonggu Shim  and Samuel E. Schrauth  and Alexander Gaeta  and Carlos Hernández-García  and Luis Plaja  and Andreas Becker  and Agnieszka Jaron-Becker  and Margaret M. Murnane  and Henry C. Kapteyn },
title = {Bright Coherent Ultrahigh Harmonics in the keV X-ray Regime from Mid-Infrared Femtosecond Lasers},
journal = {Science},
volume = {336},
number = {6086},
pages = {1287-1291},
year = {2012},
doi = {10.1126/science.1218497},
URL = {https://www.science.org/doi/abs/10.1126/science.1218497},
eprint = {https://www.science.org/doi/pdf/10.1126/science.1218497}}

@article{Xray2,
  author   = {Teichmann, S. M. and Silva, F. and Cousin, S. L. and Hemmer, M. and Biegert, J.},
  title    = {0.5-keV Soft X-ray attosecond continua},
  journal  = {Nature Communications},
  year     = {2016},
  month    = may,
  day      = {11},
  volume   = {7},
  number   = {1},
  pages    = {11493},
  issn     = {2041-1723},
  doi      = {10.1038/ncomms11493},
  url      = {https://doi.org/10.1038/ncomms11493}
}

@article{Xray3,
author = {S. L. Cousin and F. Silva and S. Teichmann and M. Hemmer and B. Buades and J. Biegert},
journal = {Opt. Lett.},
number = {18},
pages = {5383--5386},
publisher = {Optica Publishing Group},
title = {High-flux table-top soft x-ray source driven by sub-2-cycle, CEP stable, 1.85-$\mu$m 1-kHz pulses for carbon K-edge spectroscopy},
volume = {39},
month = {Sep},
year = {2014},
url = {https://opg.optica.org/ol/abstract.cfm?URI=ol-39-18-5383},
doi = {10.1364/OL.39.005383},
}

@article{
atto1,
author = {P. M. Paul  and E. S. Toma  and P. Breger  and G. Mullot  and F. Augé  and Ph. Balcou  and H. G. Muller  and P. Agostini },
title = {Observation of a Train of Attosecond Pulses from High Harmonic Generation},
journal = {Science},
volume = {292},
number = {5522},
pages = {1689-1692},
year = {2001},
doi = {10.1126/science.1059413},
URL = {https://www.science.org/doi/abs/10.1126/science.1059413},
eprint = {https://www.science.org/doi/pdf/10.1126/science.1059413}}

@article{atto2,
  author   = {Hentschel, M. and Kienberger, R. and Spielmann, Ch. and Reider, G. A. and Milosevic, N. and Brabec, T. and Corkum, P. and Heinzmann, U. and Drescher, M. and Krausz, F.},
  title    = {Attosecond metrology},
  journal  = {Nature},
  year     = {2001},
  month    = nov,
  day      = {01},
  volume   = {414},
  number   = {6863},
  pages    = {509--513},
  issn     = {1476-4687},
  doi      = {10.1038/35107000},
  url      = {https://doi.org/10.1038/35107000}
}

@article{GeneralReview,
  title = {Attosecond physics},
  author = {Krausz, Ferenc and Ivanov, Misha},
  journal = {Rev. Mod. Phys.},
  volume = {81},
  issue = {1},
  pages = {163--234},
  numpages = {0},
  year = {2009},
  month = {Feb},
  publisher = {American Physical Society},
  doi = {10.1103/RevModPhys.81.163},
  url = {https://link.aps.org/doi/10.1103/RevModPhys.81.163}
}

@article{Theidel1,
  title = {Evidence of the Quantum Optical Nature of High-Harmonic Generation},
  author = {Theidel, David and Cotte, Viviane and Sondenheimer, Ren{\'e} and Shiriaeva, Viktoriia and Froidevaux, Marie and Severin, Vladislav and Merdji-Larue, Adam and Mosel, Philip and Fr{\"o}hlich, Sven and Weber, Kim-Alessandro and Morgner, Uwe and Kovacev, Milutin and Biegert, Jens and Merdji, Hamed},
  journal = {PRX Quantum},
  volume = {5},
  issue = {4},
  pages = {040319},
  numpages = {8},
  year = {2024},
  month = {Nov},
  publisher = {American Physical Society},
  doi = {10.1103/PRXQuantum.5.040319},
  url = {https://link.aps.org/doi/10.1103/PRXQuantum.5.040319}
}

@article{theidel2,
  title = {Observation of a displaced squeezed state in high-harmonic generation},
  author = {Theidel, David and Cotte, Viviane and Heinzel, Philip and Griguer, Houssna and Weis, Mateusz and Sondenheimer, Ren{\'e} and Merdji, Hamed},
  journal = {Phys. Rev. Res.},
  volume = {7},
  issue = {3},
  pages = {033223},
  numpages = {10},
  year = {2025},
  month = {Sep},
  publisher = {American Physical Society},
  doi = {10.1103/6r6n-pxfp},
  url = {https://link.aps.org/doi/10.1103/6r6n-pxfp}
}

@INPROCEEDINGS{ido,
  author={Nisim, Ido and Chen, Zhaopin and Kaminer, Ido and Krüger, Michael},
  booktitle={2025 Conference on Lasers and Electro-Optics Europe I\& European Quantum Electronics Conference (CLEO/Europe-EQEC)}, 
  title={Quantum Tomography of Nonperturbative Harmonic Light from Solids}, 
  year={2025},
  volume={},
  number={},
  pages={1-1},
  doi={10.1109/CLEO/Europe-EQEC65582.2025.11110731}}

@article{Sili_massive_entangled,
  title = {Generation of Massively Entangled Bright States of Light during Harmonic Generation in Resonant Media},
  author = {Yi, Sili and Klimkin, Nikolai D. and Brown, Graham Gardiner and Smirnova, Olga and Patchkovskii, Serguei and Babushkin, Ihar and Ivanov, Misha},
  journal = {Phys. Rev. X},
  volume = {15},
  issue = {1},
  pages = {011023},
  numpages = {17},
  year = {2025},
  month = {Feb},
  publisher = {American Physical Society},
  doi = {10.1103/PhysRevX.15.011023},
  url = {https://link.aps.org/doi/10.1103/PhysRevX.15.011023}
}

@misc{suman2026quantumopticsharmonicgeneration,
      title={Quantum Optics of harmonic generation in the strongly driven Jaynes-Cummings-type system}, 
      author={M Suman and Sili Yi and Maria Chekhova and Misha Ivanov},
      year={2026},
      eprint={2609.06480},
      archivePrefix={arXiv},
      primaryClass={quant-ph},
      url={https://arxiv.org/abs/2609.06480}, 
}

@misc{delapena,
      title={Second-quantized numerical simulations of tunable entanglement in quantum high harmonic generation}, 
      author={Sebastián de-la-Peña and Heiko Appel and Angel Rubio and Ofer Neufeld},
      year={2026},
      eprint={2512.03987},
      archivePrefix={arXiv},
      primaryClass={quant-ph},
      url={https://arxiv.org/abs/2512.03987}, 
}

@article{Rasputnyi2024,
  author   = {Rasputnyi, Andrei and Chen, Zhaopin and Birk, Michael and Cohen, Oren and Kaminer, Ido and Kr{\"u}ger, Michael and Seletskiy, Denis and Chekhova, Maria and Tani, Francesco},
  title    = {High-harmonic generation by a bright squeezed vacuum},
  journal  = {Nature Physics},
  year     = {2024},
  month    = dec,
  day      = {01},
  volume   = {20},
  number   = {12},
  pages    = {1960--1965},
  issn     = {1745-2481},
  doi      = {10.1038/s41567-024-02659-x},
  url      = {https://doi.org/10.1038/s41567-024-02659-x}
}

@article{Heimerl2024,
  author   = {Heimerl, Jonas and Mikhaylov, Alexander and Meier, Stefan and H{\"o}llerer, Henrick and Kaminer, Ido and Chekhova, Maria and Hommelhoff, Peter},
  title    = {Multiphoton electron emission with non-classical light},
  journal  = {Nature Physics},
  year     = {2024},
  month    = jun,
  day      = {01},
  volume   = {20},
  number   = {6},
  pages    = {945--950},
  issn     = {1745-2481},
  doi      = {10.1038/s41567-024-02472-6},
  url      = {https://doi.org/10.1038/s41567-024-02472-6}
}

@article{Heimerl2025,
  author   = {Heimerl, Jonas and Rasputnyi, Andrei and P{\"o}lloth, Jonathan and Meier, Stefan and Chekhova, Maria and Hommelhoff, Peter},
  title    = {Quantum light drives electrons strongly at metal needle tips},
  journal  = {Nature Physics},
  year     = {2025},
  month    = dec,
  day      = {01},
  volume   = {21},
  number   = {12},
  pages    = {1899--1904},
  issn     = {1745-2481},
  doi      = {10.1038/s41567-025-03087-1},
  url      = {https://doi.org/10.1038/s41567-025-03087-1}
}

@article{Jiang2026,
  author   = {Jiang, Zhejun and Pan, Shengzhe and Chen, Jianqi and Zhu, Mingyu and Zhao, Chenhao and Wang, Yiwen and Zhang, Ru and Lu, Jianshi and Han, Lulu and Xiong, Suwen and Wu, Dian and Li, Wenxue and Jiang, Shicheng and Ni, Hongcheng and Wu, Jian},
  title    = {Nonlinear atomic tunnelling boosted by bright squeezed vacuum},
  journal  = {Nature},
  year     = {2026},
  month    = jun,
  day      = {01},
  volume   = {654},
  number   = {8118},
  pages    = {356--360},
  issn     = {1476-4687},
  doi      = {10.1038/s41586-026-10485-9},
  url      = {https://doi.org/10.1038/s41586-026-10485-9}
}

@misc{liu2026,
      title={Strong-field ionization of atoms with bright squeezed vacuum light}, 
      author={Haodong Liu and Xiaoxiao Long and Peizeng Li and Zijian Lyu and Yunquan Liu},
      year={2026},
      eprint={2604.06703},
      archivePrefix={arXiv},
      primaryClass={physics.atom-ph},
      url={https://arxiv.org/abs/2604.06703}, 
}

@article{singleshotbsv,
  title = {Energy- and Momentum-Resolved Single-Shot Yield Fluctuations in Bright-Squeezed-Vacuum-Driven Atomic Strong-Field Ionization},
  author = {Liu, Haodong and Long, Xiaoxiao and Li, Peizeng and Liu, Yunquan},
  journal = {Phys. Rev. Lett.},
  volume = {137},
  issue = {15},
  pages = {153201},
  numpages = {6},
  year = {2026},
  month = {Oct},
  publisher = {American Physical Society},
  doi = {10.1103/pgkx-8t5c},
  url = {https://link.aps.org/doi/10.1103/pgkx-8t5c}
}

@article{pseudocoh,
  title = {Multiphoton Effects Enhanced due to Ultrafast Photon-Number Fluctuations},
  author = {Spasibko, Kirill Yu. and Kopylov, Denis A. and Krutyanskiy, Victor L. and Murzina, Tatiana V. and Leuchs, Gerd and Chekhova, Maria V.},
  journal = {Phys. Rev. Lett.},
  volume = {119},
  issue = {22},
  pages = {223603},
  numpages = {5},
  year = {2017},
  month = {Nov},
  publisher = {American Physical Society},
  doi = {10.1103/PhysRevLett.119.223603},
  url = {https://link.aps.org/doi/10.1103/PhysRevLett.119.223603}
}

@article{Vampa_theory,
  title = {Theoretical Analysis of High-Harmonic Generation in Solids},
  author = {Vampa, G. and McDonald, C. R. and Orlando, G. and Klug, D. D. and Corkum, P. B. and Brabec, T.},
  journal = {Phys. Rev. Lett.},
  volume = {113},
  issue = {7},
  pages = {073901},
  numpages = {5},
  year = {2014},
  month = {Aug},
  publisher = {American Physical Society},
  doi = {10.1103/PhysRevLett.113.073901},
  url = {https://link.aps.org/doi/10.1103/PhysRevLett.113.073901}
}

@incollection{BookHHGsolids,
  author    = {Ishikawa, Kenichi L. and Shinohara, Yasushi and Sato, Takeshi and Otobe, Tomohito},
  title     = {Strong-Field Electron Dynamics in Solids},
  booktitle = {Ultrafast Electronic and Structural Dynamics},
  editor    = {Ueda, Kiyoshi},
  publisher = {Springer},
  address   = {Singapore},
  year      = {2024},
  pages     = {119--154},
  doi       = {10.1007/978-981-97-2914-2_4}
}

@article{SFApaper,
  author  = {Amini, Kasra and Biegert, Jens and Calegari, Francesca and Chac{\'o}n, Alexis and Ciappina, Marcelo F. and Dauphin, Alexandre and Efimov, Dmitry K. and Figueira de Morisson Faria, Carla and Giergiel, Krzysztof and Gniewek, Piotr and others},
  title   = {Symphony on strong field approximation},
  journal = {Reports on Progress in Physics},
  volume  = {82},
  number  = {11},
  pages   = {116001},
  year    = {2019},
  doi     = {10.1088/1361-6633/ab2bb1}
}

@article{quantuminatto,
  author  = {Cruz-Rodriguez, Lidice and Dey, Diptesh and Freibert, Antonia and others},
  title   = {Quantum phenomena in attosecond science},
  journal = {Nature Reviews Physics},
  volume  = {6},
  pages   = {691--704},
  year    = {2024},
  doi     = {10.1038/s42254-024-00769-2}
}

@article{entangledphotonpairs,
author = {Zijian Lyu and Fengxiao Sun and Sili Yi and Jingze Li and Haodong Liu and Qiongyi He and Qihuang Gong and Misha Ivanov and Yunquan Liu},
title = {{Quantum high-harmonic generation with entangled photon pairs}},
volume = {9},
journal = {Advanced Photonics},
number = {1},
publisher = {SPIE},
pages = {016001},
year = {2026},
doi = {10.1117/1.AP.9.1.016001},
URL = {https://doi.org/10.1117/1.AP.9.1.016001}
}

@article{GaPbandgap,
  author   = {Shin, Hongjoo and Hong, Doosun and Cho, Hyunjin and Jang, Hanhwi and Kim, Geon Yeong and Song, Kyeong Min and Choi, Min-Jae and Kim, Donghun and Jung, Yeon Sik},
  title    = {Indirect-to-direct bandgap transition in {GaP} semiconductors through quantum shell formation on {ZnS} nanocrystals},
  journal  = {Nature Communications},
  year     = {2024},
  month    = sep,
  day      = {16},
  volume   = {15},
  number   = {1},
  pages    = {8125},
  issn     = {2041-1723},
  doi      = {10.1038/s41467-024-52535-8},
  url      = {https://doi.org/10.1038/s41467-024-52535-8}
}

@article{Blueshift,
author = {B. M. Penetrante and J. N. Bardsley and W. M. Wood and C. W. Siders and M. C. Downer},
journal = {J. Opt. Soc. Am. B},
number = {11},
pages = {2032--2040},
publisher = {Optica Publishing Group},
title = {Ionization-induced frequency shifts in intense femtosecond laser pulses},
volume = {9},
month = {Nov},
year = {1992},
url = {https://opg.optica.org/josab/abstract.cfm?URI=josab-9-11-2032},
doi = {10.1364/JOSAB.9.002032},
}

@article{ReviewHHGspectroscopy,
  author    = {Heide, Christian and Kobayashi, Yuki and Haque, Sheikh Rubaiat Ul and Ghimire, Shambhu},
  title     = {Ultrafast high-harmonic spectroscopy of solids},
  journal   = {Nature Physics},
  volume    = {20},
  number    = {10},
  pages     = {1546--1557},
  year      = {2024},
  month     = oct,
  doi       = {10.1038/s41567-024-02640-8},
  url       = {https://doi.org/10.1038/s41567-024-02640-8}
}

@article{Petahertzelectronics,
  author    = {Heide, Christian and Keathley, Phillip D. and Kling, Matthias F.},
  title     = {Petahertz electronics},
  journal   = {Nature Reviews Physics},
  volume    = {6},
  pages     = {648--662},
  year      = {2024},
  doi       = {10.1038/s42254-024-00764-7},
  url       = {https://doi.org/10.1038/s42254-024-00764-7}
}

@article{Kira2011,
  author    = {Kira, Mackillo and Koch, Stephan W. and Smith, Ryan P. and Hunter, Andrew E. and Cundiff, Steven T.},
  title     = {Quantum spectroscopy with {Schr{\"o}dinger}-cat states},
  journal   = {Nature Physics},
  volume    = {7},
  number    = {10},
  pages     = {799--804},
  year      = {2011},
  month     = oct,
  doi       = {10.1038/nphys2091},
  url       = {https://doi.org/10.1038/nphys2091}
}

@article{channelclosingATIPaulus,
doi = {10.1088/0953-4075/35/2/302},
url = {https://doi.org/10.1088/0953-4075/35/2/302},
year = {2002},
month = {jan},
publisher = {},
volume = {35},
number = {2},
pages = {217},
author = {R Kopold and W Becker and M Kleber and G G Paulus},
title = {Channel-closing effects in
high-order above-threshold ionization and high-order harmonic
generation},
journal = {Journal of Physics B: Atomic, Molecular and Optical Physics}
}

@article{ChannelclosingBurgdofer2,
  title = {Fine-scale oscillations in the wavelength and intensity dependence of high-order harmonic generation: Connection with channel closings},
  author = {Ishikawa, K. L. and Schiessl, K. and Persson, E. and Burgd{\"o}rfer, J.},
  journal = {Phys. Rev. A},
  volume = {79},
  issue = {3},
  pages = {033411},
  numpages = {10},
  year = {2009},
  month = {Mar},
  publisher = {American Physical Society},
  doi = {10.1103/PhysRevA.79.033411},
  url = {https://link.aps.org/doi/10.1103/PhysRevA.79.033411}
}

@article{ChannelclosingBurgdofer1,
  title = {Quantum Path Interference in the Wavelength Dependence of High-Harmonic Generation},
  author = {Schiessl, K. and Ishikawa, K. L. and Persson, E. and Burgd{\"o}rfer, J.},
  journal = {Phys. Rev. Lett.},
  volume = {99},
  issue = {25},
  pages = {253903},
  numpages = {4},
  year = {2007},
  month = {Dec},
  publisher = {American Physical Society},
  doi = {10.1103/PhysRevLett.99.253903},
  url = {https://link.aps.org/doi/10.1103/PhysRevLett.99.253903}
}

@misc{DudovichBSVperturb,
      title={Attosecond-resolved quantum fluctuations of light and matter}, 
      author={Matan Even Tzur and Chen Mor and Noa Yaffe and Michael Birk and Andrei Rasputnyi and Omer Kneller and Ido Nisim and Ido Kaminer and Maria Chekhova and Michael Krueger and Misha Ivanov and Nirit Dudovich and Oren Cohen},
      year={2025},
      eprint={2511.18362},
      archivePrefix={arXiv},
      primaryClass={physics.optics},
      url={https://arxiv.org/abs/2511.18362}, 
}

@article{Lemieux2025,
  author    = {Lemieux, Samuel and Jalil, Sohail A. and Purschke, David N. and Boroumand, Neda and Hammond, T. J. and Villeneuve, David M. and Naumov, Andrei Yu. and Brabec, Thomas and Vampa, Giulio},
  title     = {Photon bunching in high-harmonic emission controlled by quantum light},
  journal   = {Nature Photonics},
  volume    = {19},
  number    = {7},
  pages     = {767--771},
  year      = {2025},
  doi       = {10.1038/s41566-025-01673-6},
  url       = {https://doi.org/10.1038/s41566-025-01673-6}
}

@article{g2normalharmonics,
author = {Rafael T. Winkler and Nikolai Semenov and Denitsa Baykusheva},
journal = {Opt. Express},
number = {23},
pages = {44757--44768},
publisher = {Optica Publishing Group},
title = {Nonlinear amplification of classical intensity noise and its impact on g(2)-measurements},
volume = {34},
month = {Nov},
year = {2026},
url = {https://opg.optica.org/oe/abstract.cfm?URI=oe-34-23-44757},
doi = {10.1364/OE.608701},
}

\end{document}